\pdfoutput=1
\documentclass[sigplan,nonacm]{acmart}
\AtBeginDocument{%
  }

\usepackage{xspace}
\usepackage{tabularx}
\usepackage{enumitem}
\newcommand{\sys}{RTA-EP\xspace}
\usepackage{comment}
\newcommand{\fillonly}{fill-only\xspace}

\newcommand{\stepnum}[1]{\textcircled{\scriptsize #1}}

\setcopyright{acmlicensed}
\copyrightyear{2018}
\acmYear{2018}
\acmDOI{XXXXXXX.XXXXXXX}
\acmConference[Conference acronym 'XX]{Make sure to enter the correct
  conference title from your rights confirmation email}{June 03--05,
  2018}{Woodstock, NY}
\acmISBN{978-1-4503-XXXX-X/2018/06}

\begin{document}

\title[]{RTA-EP: Harnessing Ray Tracing Accelerators
for Expert Prefetching in MoE Inference}

%% 作者信息按 HotCRP #850 的作者栏填写；邮箱、单位如需调整直接改这里，再运行 python -B build_arxiv.py
\author{Xinjin Gao}
\affiliation{%
  \institution{National University of Defense Technology}
  \city{Changsha}
  \country{China}}
\email{747282718@qq.com}

\author{Wei Chen}
\affiliation{%
  \institution{National University of Defense Technology}
  \city{Changsha}
  \country{China}}
\email{chenwei@nudt.edu.cn}

\author{Sen Yang}
\affiliation{%
  \institution{National University of Defense Technology}
  \city{Changsha}
  \country{China}}
\email{yangsen\_@nudt.edu.cn}

\author{Mingxin Tang}
\affiliation{%
  \institution{National University of Defense Technology}
  \city{Changsha}
  \country{China}}
\email{tangmingxin16@nudt.edu.cn}

\author{Xia Zhao}
\email{zhaoxiahust@gmail.com}

\renewcommand{\shortauthors}{Gao et al.}

\begin{abstract}
Small-batch Mixture-of-Experts (MoE) decoding is often
limited by transfers of GPU-resident expert weights, which
see little reuse across tokens. The preceding attention
phase can leave DRAM bandwidth and L2 capacity available
for staging expert weights, with the opportunity varying
across batch sizes and context lengths. However, routing
identifies the required experts only after attention,
and speculative transfers can delay attention through
memory contention.

We propose \sys{}, a hardware--software co-design that
repurposes otherwise idle ray tracing accelerators (RTAs)
as autonomous expert-weight prefetchers. Software supplies
predicted expert identifiers and fixed weight layouts before
attention. RTAs reuse existing state and request-handling
resources to generate requests and stage weight tiles in
shared L2 independently of streaming multiprocessor (SM)
instruction issue, limiting hardware additions.
A configurable L2 protection budget, demand-priority
arbitration, and queue-occupancy feedback limit interference.
Routing feedback and expert consumption guide cancellation
of speculative work and release of cache protection.
We evaluate \sys{} with all expert weights resident in
GPU device memory. Across five MoE model configurations, \sys{} achieves
$1.07$--$1.26\times$ per-layer speedup over no prefetching
(geometric mean: $1.14\times$), with minor hardware overhead.
\end{abstract}

\maketitle

\section{Introduction}
\label{sec:intro}

MoE architectures expand model capacity
while activating only a subset of expert feed-forward networks
(FFNs) for each token~\cite{shazeer2017moe,switch,mixtral,deepseekv2,qwen3}. Small-batch
decoding is an important operating regime for latency-sensitive
MoE inference~\cite{cascade,h2llm}. When request concurrency is
limited, accumulating larger batches would delay responses.
Although sparse activation reduces computation, the selected
experts still require their weights to be supplied for
execution. At small batch sizes, these weights are reused
across few tokens, making their transfer cost difficult
to amortize~\cite{huang2024toward,h2llm}.

Expert-offloading systems such as ProMoE and
HOBBIT~\cite{promoe,hobbit,moeinfinity,fiddler,hybrimoe,moelightning,adapmoe,daop} reduce the overhead of loading
experts into GPU memory when the model exceeds the available
device-memory capacity. However, expert-weight movement
remains a bottleneck even when all expert weights already
reside in GPU device memory. GPU residency eliminates
host-to-device weight transfers during decoding, but the
selected weights must still traverse the GPU memory hierarchy
to reach the compute cores. Our measurements show that
small-batch expert FFNs approach the available DRAM bandwidth
while leaving much of the GPU's compute capacity unused.
We target this remaining bottleneck, i.e., supplying GPU-resident
expert weights to the FFN sooner.

We observe an opportunity to use otherwise unused bandwidth
during the preceding attention phase to deliver expert weights
before demand. Attention leaves DRAM bandwidth available
for these transfers, with the amount varying across context
lengths and batch sizes. Our capacity-sensitivity experiments
also identify L2 capacity that can be used for weight staging
with limited impact on attention. Together, these observations
suggest staging selected expert-weight tiles in shared L2
during attention. Tiles that arrive before demand and remain
resident can serve subsequent FFN accesses from L2, reducing
the DRAM service exposed during expert execution.

Two challenges make this overlap difficult. First, the router
selects experts from the post-attention representation, so the
actual expert identifiers become available only after the
attention window has passed. Prediction is therefore needed
to expose candidate weight accesses earlier~\cite{pregated,fate,preattention}. Second,
prefetching can interfere with attention. A separate software
prefetch kernel incurs launch and instruction-issue costs~\cite{kvl2,preserve},
while speculative requests compete with attention for cache
capacity, request queues, and DRAM bandwidth~\cite{fdp,padc}. Prefetching
reduces layer latency only when the FFN time saved exceeds
the overhead added to attention.

Our key insight is that early expert prediction exposes
candidate weight accesses that can be delegated to an
autonomous prefetch executor built from otherwise idle
RTA resources. Although expert
selection varies across tokens, each expert's weight layout
remains fixed during inference. Given candidate identifiers
and layout information, the executor can generate weight
addresses from base addresses, strides, and tile bounds.
It must also retain its worklist, track outstanding requests,
and adapt issue as memory demand changes. RTAs already
maintain local state and handle memory requests for autonomous
traversal~\cite{turing,vulkansim}. Thus, we
extend these resources with expert-weight address generation,
persistent prefetch contexts, and demand-sensitive issue
control to sustain prefetch execution across kernel boundaries.

In this work, we propose \sys{}, a hardware--software co-design that turns
software-supplied expert worklists into autonomous L2
prefetches. Using Fate's cross-layer router-reuse
predictor~\cite{fate}, software predicts candidate experts
during the preceding layer's FFN and records their identifiers
in a per-layer descriptor in device memory. Launch control
in the GPU command processor delivers this descriptor and
the corresponding weight layouts to the RTAs before enabling
prefetch issue alongside attention. The RTAs generate
addresses for disjoint weight tiles following the expected
FFN consumption order and issue fill-only requests to shared
L2, independently of SM instruction issue. These requests
place weights in shared L2 and return only completion
metadata to RTAs. In this case, during the subsequent FFN phase, SMs can read the
prefetched weights directly from shared L2.

\sys{} manages cache retention and speculative traffic to
limit interference with executing kernels. A configurable
budget bounds the L2 capacity protected for prefetched
weights. Demand-priority arbitration gives demand requests
precedence at shared request interfaces, while queue-occupancy
feedback throttles prefetch issue as memory pressure rises.
When actual routing becomes available, \sys{} cancels
unstarted tiles for incorrectly predicted experts and releases
their cache protection. As the FFN consumes weights,
protection is released and prefetch work that has fallen
behind demand is skipped. Together, these mechanisms
coordinate speculative weight delivery with FFN progress
while limiting interference with demand accesses.

We make the following contributions:
\begin{itemize}
\item We characterize a phase imbalance in small-batch MoE
decoding where attention leaves DRAM bandwidth and L2 capacity
available that can be used to reduce the weight-transfer
latency exposed during the following expert FFN.

\item We design an autonomous expert-prefetch mode for RTAs,
extending existing state and request-handling resources with
software-supplied expert worklists, weight-address generation,
and persistent execution across kernel boundaries.

\item We coordinate speculative request issue, bounded cache
protection, and routing feedback with FFN progress to retain
useful prefetched weights and limit interference with demand
accesses.

\item We evaluate \sys{} with all expert weights resident in GPU
device memory. Across five MoE model configurations,
\sys{} achieves $1.07$--$1.26\times$ per-layer speedup
over no prefetching, with a geometric mean of $1.14\times$.
It further outperforms the idealized SW-Hint software
prefetching baseline by a geometric mean of 7.7\%.
The design limits hardware additions by reusing existing
RTA state and request-handling resources.
\end{itemize}

\section{Background and Motivation}
\label{sec:motivation}

\begin{figure}[t]
  \centering
  \includegraphics[width=0.45\textwidth]{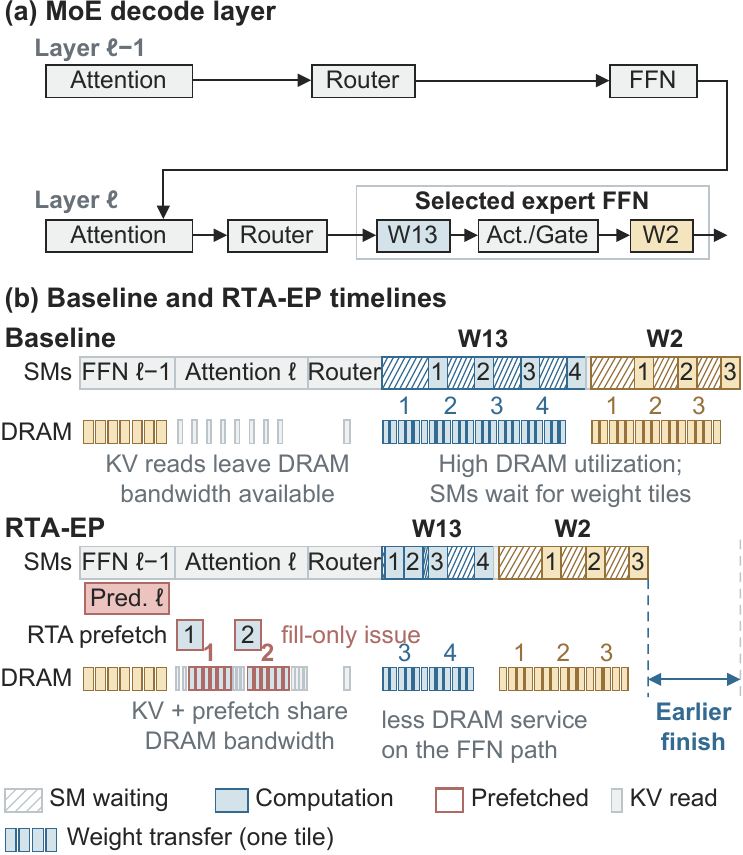}
  \vspace{-1em}
  \caption{MoE decoding and the prefetch opportunity.
  (a) Computation flow through consecutive MoE decoder layers.
  (b) Prefetching expert weights during attention reduces
  memory stalls in the subsequent FFN.
  Act./Gate denotes activation and gating.}
  \label{fig:moe_prefetch_window}
\end{figure}

Autoregressive LLM inference consists of prefill and decoding.
Prefill processes the prompt and populates the key--value (KV)
cache. Each decoding step generates one token per sequence,
reusing cached keys and values from preceding
tokens~\cite{vllm}. We target small-batch decoding on GPUs with
expert weights resident in device memory, where batch size
denotes the number of sequences processed together.

MoE layers replace the dense FFN with multiple expert
FFNs~\cite{shazeer2017moe,switch}.
Figure~\ref{fig:moe_prefetch_window}(a) shows the computation
flow through consecutive MoE decoder layers.
For each token, a router selects the Top-$k$ routed experts
using the post-attention representation; their outputs are
combined using routing weights~\cite{deepseekv2,qwen3}.
Some models additionally execute shared experts for every
token~\cite{deepseekv2}. The gated expert FFNs considered here
comprise a fused gate-and-up projection ($W_{13}$),
elementwise activation and gating, and a down projection
($W_2$). Expert selection varies across
tokens~\cite{notallmodels,crosslayer}, while each expert's
weights and memory layout remain fixed during inference.

Figure~\ref{fig:moe_prefetch_window}(b) illustrates the
prefetch opportunity. In the baseline, the SMs stall while
waiting for expert-weight tiles from DRAM during FFN
execution. The preceding attention phase can leave DRAM
bandwidth and L2 capacity available for staging these tiles.
Moving selected weight transfers into this phase can reduce
the memory stalls exposed during the subsequent FFN.
Exploiting this window requires early knowledge of candidate
experts. Actual routing depends on the attention output and
therefore cannot supply expert identifiers at the start of
attention~\cite{pregated,fate,specprefetch,preattention,specmd}. Thus,
\sys{} predicts candidate experts for layer~$\ell$ during
layer~$\ell{-}1$'s FFN, enabling repurposed ray tracing
accelerators (RTAs) to prefetch their weight tiles into shared
L2 during layer~$\ell$'s attention.
The subsequent FFN follows the actual router output and can
read the prefetched weights from L2, provided the tiles arrive
before demand and remain resident until use.

Realizing this overlap requires capacity to retain prefetched
tiles, an executor to generate and issue their requests
alongside attention, and bandwidth to deliver them before
demand. The following subsections examine these requirements
through the L2 capacity available during attention, the
suitability of idle RTAs, and the available DRAM bandwidth.

\subsection{L2 Capacity Available During Attention}
\label{sec:motivation:wall}

\begin{figure}[t]
  \centering
  \includegraphics[width=0.9\columnwidth]{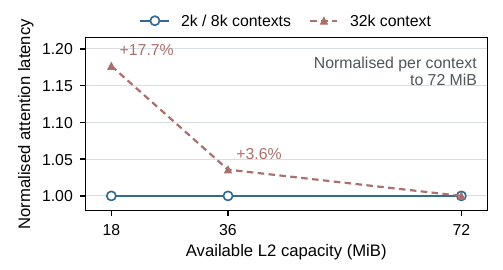}
  \vspace{-1em}
  \caption{Attention's L2 capacity sensitivity
    (Detailed experimental setup is in Section~\ref{sec:method}).}
  \label{fig:attn_l2_capacity}
\end{figure}

At low decode batch sizes, expert FFNs have limited weight reuse and low arithmetic intensity~\cite{huang2024toward,h2llm,cascade}. On the GPU used in this study, the measured expert FFN sustains approximately 90\% of peak DRAM bandwidth while SM utilisation remains below 10\%. Weight delivery therefore dominates FFN execution in these configurations.
On the other hand,
the cache capacity available for staging weights for future use depends on attention's sensitivity
to L2 capacity. Figure~\ref{fig:attn_l2_capacity} shows that, at batch
size~1, reducing capacity from 72\,MiB to 18\,MiB leaves attention
latency almost unchanged at 2k and 8k contexts. At 32k context,
reducing capacity to 36\,MiB and 18\,MiB increases latency by 3.6\%
and 17.7\%, respectively. These results motivate a context-dependent staging budget where
short contexts permit more extensive weight staging, while
longer contexts retain an opportunity to stage a smaller subset
of expert weights alongside attention.

\noindent\textbf{Observation 1.}
In the evaluated short-context configurations, L2 capacity that
provides little benefit to attention can accelerate the following
FFN when used to stage selected expert weights.

\subsection{Regular Weight Addresses and RTA Reuse}
\label{sec:motivation:rta}

Expert selection varies across tokens, but each expert's weight layout
is fixed during inference. Given an expert identifier, base addresses,
strides, and tile bounds determine its weight-address stream. Software
can therefore predict \emph{which experts} are needed and supply their
layouts, leaving address generation and request issue to hardware.

\begin{figure}[t]
  \centering
  \includegraphics[width=0.9\columnwidth]{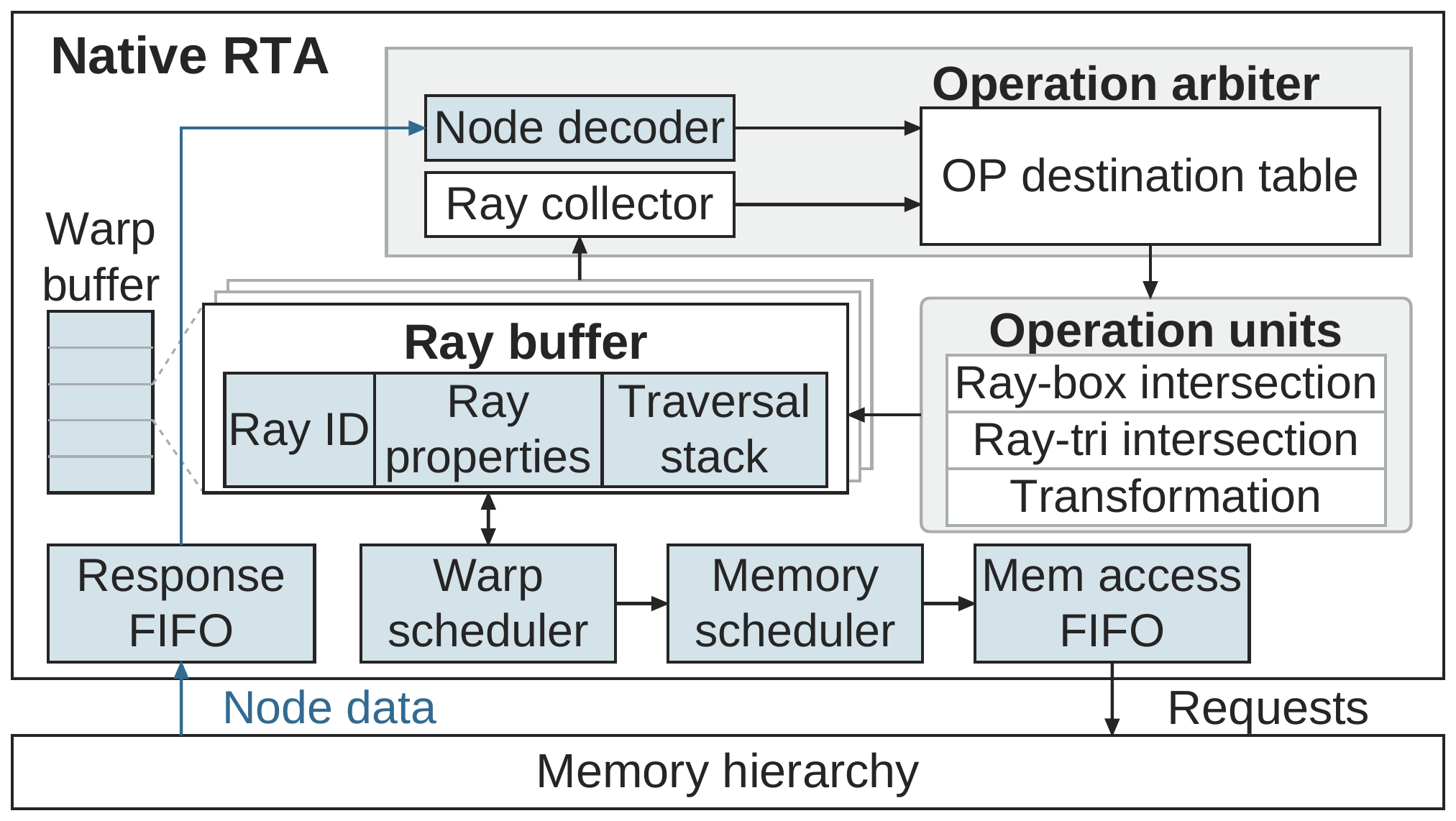}
  \vspace{-1em}
  \caption{Native RTA organisation based on prior architectural
    models~\cite{vulkansim,tta,heliostat}. Blue blocks indicate the
    state, memory-path, and datapath resources reused by \sys.}
  \label{fig:rta}
  \Description{A native RTA with local traversal state, scheduling,
    memory-access and response FIFOs, a node decoder, and operation
    units. Highlighted resources are reused for expert-weight
    address generation and prefetch execution.}
\end{figure}

GPUs usually contain ray tracing accelerators (RTAs) that accelerate
bounding-volume hierarchy traversal and intersection
tests~\cite{turing,vulkansim,intersectpred,tta}. In the architectural models used in this
study, an RTA maintains local traversal state, schedules memory
requests, tracks outstanding accesses, and handles responses
(Figure~\ref{fig:rta})~\cite{vulkansim,treelet}. These resources support traversal without an
SM load instruction for every node access. Prior work~\cite{rtnn,rtknns,juno,arkade} extends RTAs
to general tree traversal~\cite{tta}, hierarchical search~\cite{hsu},
and page-table walks~\cite{heliostat}.
Similarly, no ray-tracing work is dispatched during the MoE execution targeted
here, leaving these resources idle. Regular weight layouts allow
\sys{} to repurpose the RTA's datapath for tile-address generation
while reusing its state and request machinery to track progress and
regulate issue alongside attention. This organisation supports a
prefetch executor that advances without per-request SM instructions.

\sys{} retains prefetch context across kernel boundaries and adds a
fill-only interface that installs weights in shared L2 and returns
completion metadata to the RTA. Each RTA prefetches a disjoint subset
of tiles where FFN CTAs on any SM can consume them through shared L2.
The design section details context management and the controls that
prioritise demand traffic.

\noindent\textbf{Observation 2.}
Fixed expert-weight layouts enable idle RTAs to generate prefetch
addresses from software-supplied expert identifiers and layout
parameters, reusing their local state and memory-request machinery.

\subsection{Attention as a Prefetch Window}
\label{sec:motivation:budget}

\begin{figure}[t]
  \centering
  \includegraphics[width=0.9\columnwidth]{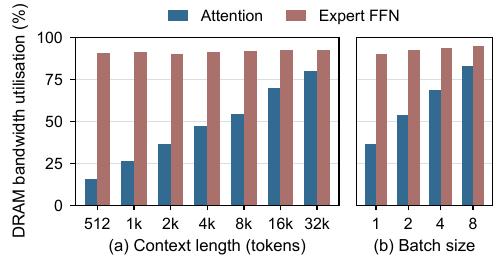}
  \vspace{-1em}
  \caption{Attention and expert-FFN DRAM utilization.}
  \label{fig:attn_ffn_dram_util}
\end{figure}

Attention and expert FFNs place different demands on DRAM.
Figure~\ref{fig:attn_ffn_dram_util} shows that, at batch size~1 and
contexts from 512 to 8k, attention uses 16--54\% of peak DRAM
bandwidth, whereas the following expert FFN uses 91--92\%. This
imbalance exposes a transfer opportunity immediately before the
bandwidth-intensive FFN.
Low-batch expert FFNs stream weight matrices with little reuse
across tokens. Increasing context length or batch size enlarges
attention's KV workload, raising its measured DRAM utilisation to
80\% at 32k context and 83\% at batch size~8. The bandwidth
imbalance therefore persists in these configurations, with less
spare bandwidth available for concurrent weight transfers.

Combined with the L2 capacity opportunity in
Section~\ref{sec:motivation:wall}, this imbalance motivates staging
selected expert-weight tiles during attention. Because actual
routing follows attention, \sys{} predicts candidate experts during
the preceding layer's FFN, enabling RTAs to transfer their weights
during the current layer's attention
(Figure~\ref{fig:moe_prefetch_window}). Tiles retained in L2 reduce
the weight traffic served from DRAM during the FFN. Actual routing
determines which experts execute, so prediction errors do not
affect inference correctness.
Exploiting this headroom requires controlling interference, since
prefetches compete with attention for cache capacity, queue entries,
and memory service~\cite{fdp,padc,ebrahimi2009,jog2013}. A configurable L2 budget bounds the capacity
protected for prefetched tiles, while demand-priority arbitration
and issue throttling limit contention along the request path.

\noindent\textbf{Observation 3.}
Attention leaves DRAM bandwidth available for early expert-weight
transfers across the evaluated configurations. Predicting likely
experts enables this overlap, with prefetch traffic regulated to
accommodate attention's changing memory demand.

\section{\sys{} Overview}
\label{sec:overview}

\sys{} overlaps expert-weight transfers with attention by combining
software prediction with autonomous prefetching on idle RTAs.
Software identifies likely experts before attention, and RTAs stage
selected weight tiles in shared L2. Actual routing determines expert
execution, preserving inference correctness when predictions are wrong.

\begin{figure}[t]
  \centering
  \includegraphics[width=0.8\columnwidth]{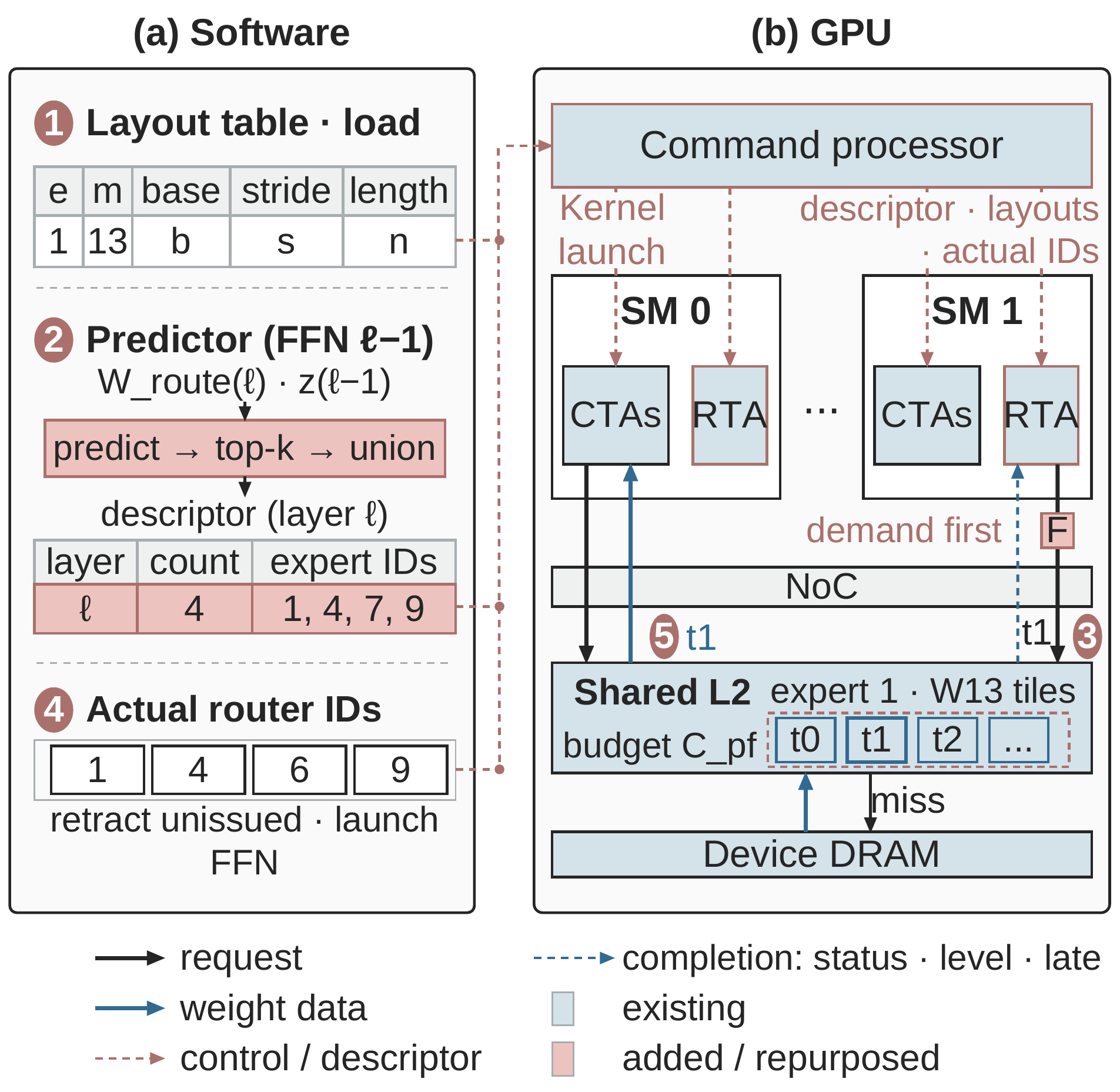}
    \vspace{-1em}
\caption{\sys{} organization.
  Blue denotes existing resources; red denotes additions or
  repurposed resources.}
  \label{fig:overview}
\end{figure}

\begin{figure}[t]
  \centering
  \includegraphics[width=0.9\columnwidth]{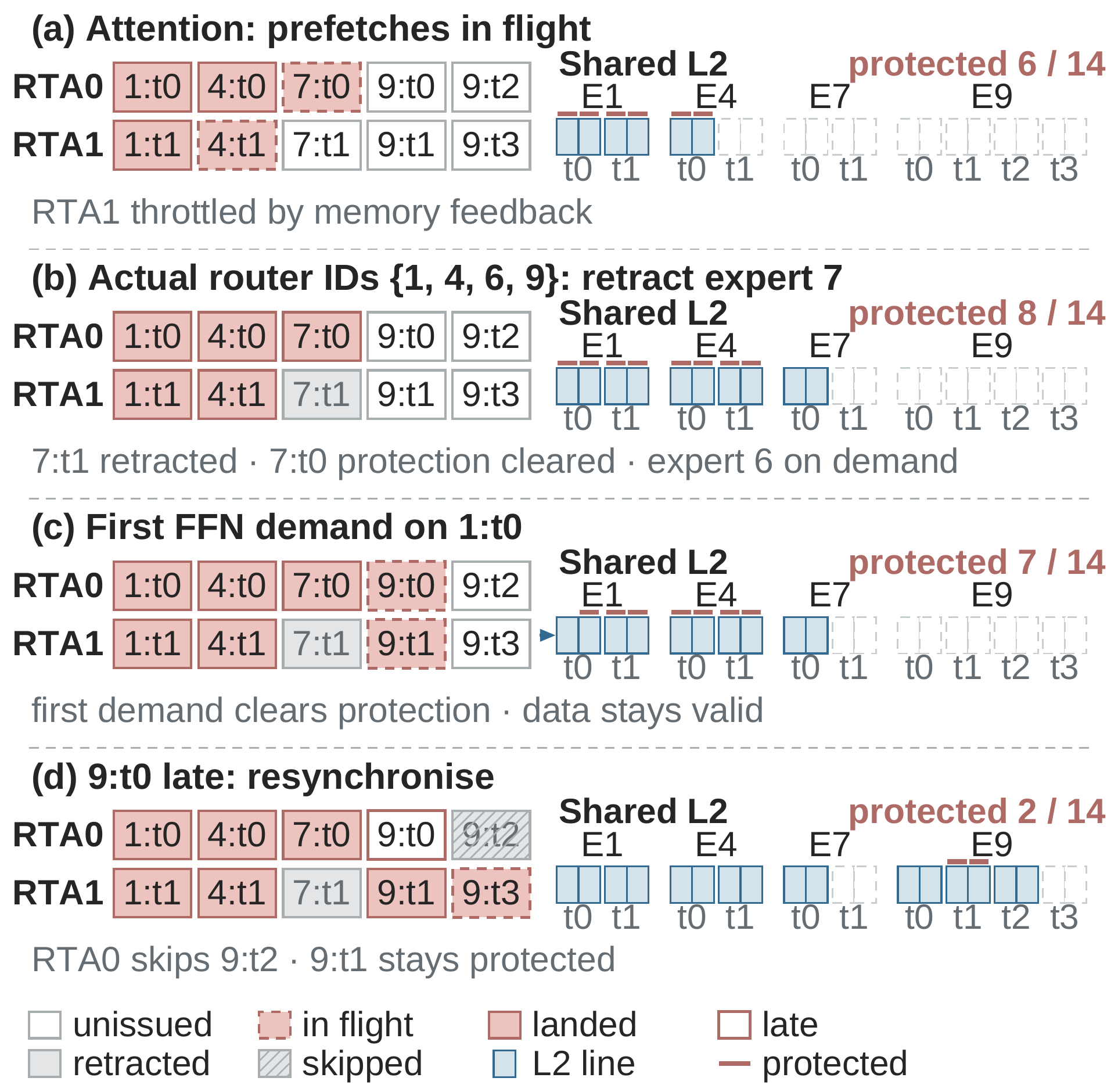}
\caption{Tile ownership and lifecycle.}
  \label{fig:tile_ownership}
  \label{fig:l2_staging_budget}
\end{figure}

\paragraph{System organization.}
Figure~\ref{fig:overview} shows the software--hardware interface
and memory paths. The runtime registers expert-weight layouts and
prefetch configuration at model setup~\stepnum{1}. During the
preceding layer's FFN, the predictor uses that layer's expert-block
input to generate candidate IDs for the current layer and writes a
layer descriptor~\stepnum{2}. The runtime also supplies actual
router IDs when routing completes~\stepnum{4}. Launch control in
the command processor delivers these records to the RTAs.
All RTAs receive the candidate list, but a static ownership rule
assigns each RTA disjoint weight tiles. Each RTA generates addresses
for its tiles and issues \fillonly{} requests~\stepnum{3}, which
bypass L1 and populate shared L2. The RTA receives completion
metadata; weight payloads remain in the memory hierarchy for FFN
demand accesses~\stepnum{5}. Any SM can consume a staged tile,
so prefetch ownership does not constrain CTA scheduling.
A GPU-wide budget $C_{\mathrm{pf}}$ bounds protected L2 occupancy,
while demand priority and occupancy-based throttling regulate
prefetch traffic.

\paragraph{Execution workflow.}
Figure~\ref{fig:tile_ownership} follows tiles for predicted experts
$\{1,4,7,9\}$. RTA0 owns tiles $t_0,t_2$, and RTA1 owns
$t_1,t_3$. During attention, both RTAs prefetch their assigned
tiles under the traffic controls; Figure~\ref{fig:tile_ownership}(a)
shows RTA1 throttled by memory feedback.
When routing produces $\{1,4,6,9\}$, feedback removes the unissued
tile $7\!:\!t_1$ and clears protection on the resident
$7\!:\!t_0$ (Figure~\ref{fig:tile_ownership}(b)). Already-issued
requests complete normally. Expert~6, which was absent from the
prediction, is fetched through the normal FFN demand path.
The FFN then consumes staged weights from L2. Its first access to
$1\!:\!t_0$ releases the accessed line's protection without
invalidating its data (Figure~\ref{fig:tile_ownership}(c)).
The RTA context persists across kernel launches, allowing pending
prefetches to continue during the FFN under the same demand priority
and throttling. As L2 hits reduce FFN demand traffic to DRAM, RTAs
can use available bandwidth to fetch tiles ahead of consumption.
When demand overtakes prefetching, resynchronisation suppresses
unissued work behind demand. Figure~\ref{fig:tile_ownership}(d)
shows a late completion for $9\!:\!t_0$, while timely
$9\!:\!t_1$ remains protected for its consumer.

\section{\sys{} Microarchitecture}
\label{sec:design}

\sys{} implements expert-weight prefetching through four cooperating
mechanisms: a software interface that supplies candidate experts and
layouts, an RTA mode that generates fill-only requests, L2 protection
that retains selected weights until demand, and traffic controls that
regulate issue alongside attention and the FFN.

\subsection{Expert Prediction and Software Interface}
\label{sec:design:software}

\begin{figure}[t]
  \centering
  \includegraphics[width=0.9\columnwidth]{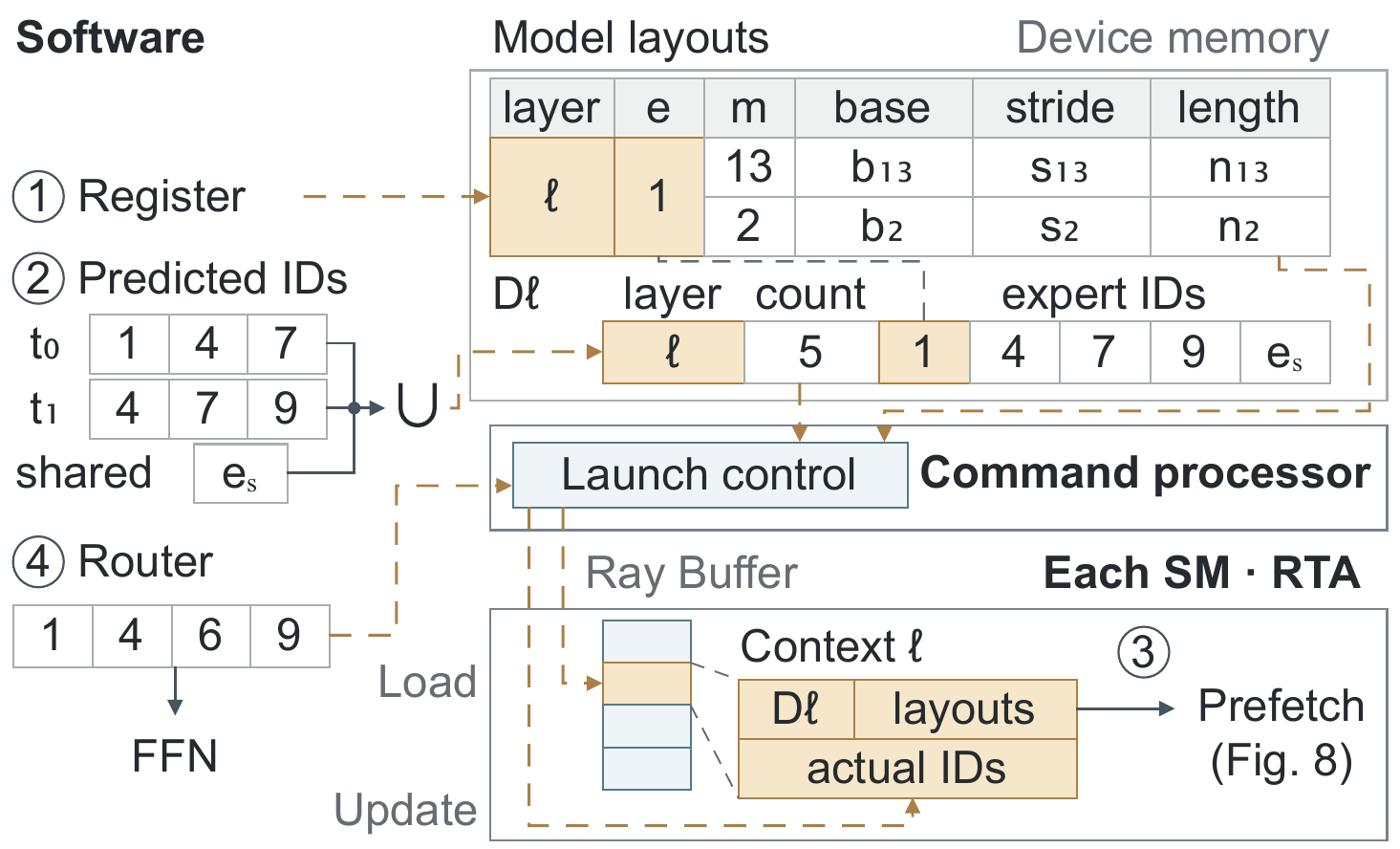}
  \vspace{-1em}
 \caption{Software-to-RTA interface.
  Step numbers follow Figure~\ref{fig:overview}.
  Red dashed arrows denote metadata delivery; grey denotes
  layout lookup.}
  \label{fig:sw_interface}
\end{figure}

The interface separates model-wide weight layouts from the candidate
experts selected at each decode step (Figure~\ref{fig:sw_interface}).
At model load, the runtime registers each expert matrix's base address,
tile stride, and valid bounds, together with shared-expert IDs and the
ownership rule. Layout records describe the stored representation,
including packing and padding; the RTA generates addresses without
interpreting or dequantising weights. The runtime also configures the
layer's protection budget, $C_{\mathrm{pf}}$.

To predict experts before attention, the default predictor applies
layer~$\ell$'s router matrix to $z_{\ell-1}$, the preceding layer's
expert-block input~\cite{fate}:
\begin{equation}
  \widehat{\mathcal E}_{\ell}
  = \operatorname{TopK}\!\left(
    W_{\ell}^{\mathrm{route}}z_{\ell-1},k
  \right).
  \label{eq:design:prediction}
\end{equation}
This GEMV runs alongside layer~$\ell-1$'s FFN so that candidate IDs
are available before layer~$\ell$'s attention; the first layer uses
its own pre-attention input. Actual routing uses the post-attention
representation and determines expert execution and output combination
weights. For a batch, software deduplicates the union of per-token
predictions and inserts shared experts, whose use is deterministic.
Each expert therefore appears once in the candidate list. A larger
union increases potential prefetch work without automatically
increasing $C_{\mathrm{pf}}$. The interface also accepts other
predictors that provide candidate IDs with sufficient lead time.

Software conveys the candidate list through a device-memory descriptor
containing the layer identifier, candidate count, and candidate IDs.
Launch control in the command processor delivers this descriptor and
the required layouts to every RTA before enabling issue alongside
attention. Each RTA holds only the current layer's metadata in its
repurposed SRAM. Prediction execution and metadata delivery incur
software and interface costs; autonomous RTA issue eliminates the
need for an SM instruction for each subsequent prefetch request.
After routing completes, launch control supplies the actual expert
list to the same context, enabling retraction
(Section~\ref{sec:design:order}). These metadata exchanges preserve
the attention and FFN kernels' arithmetic and demand-access
instructions.

\subsection{RTA Prefetch Mode and Fill-Only Requests}
\label{sec:design:fillonly}
\label{sec:design:reuse}
\label{sec:design:discussion}

\begin{figure}[t]
  \centering
  \includegraphics[width=0.9\columnwidth]{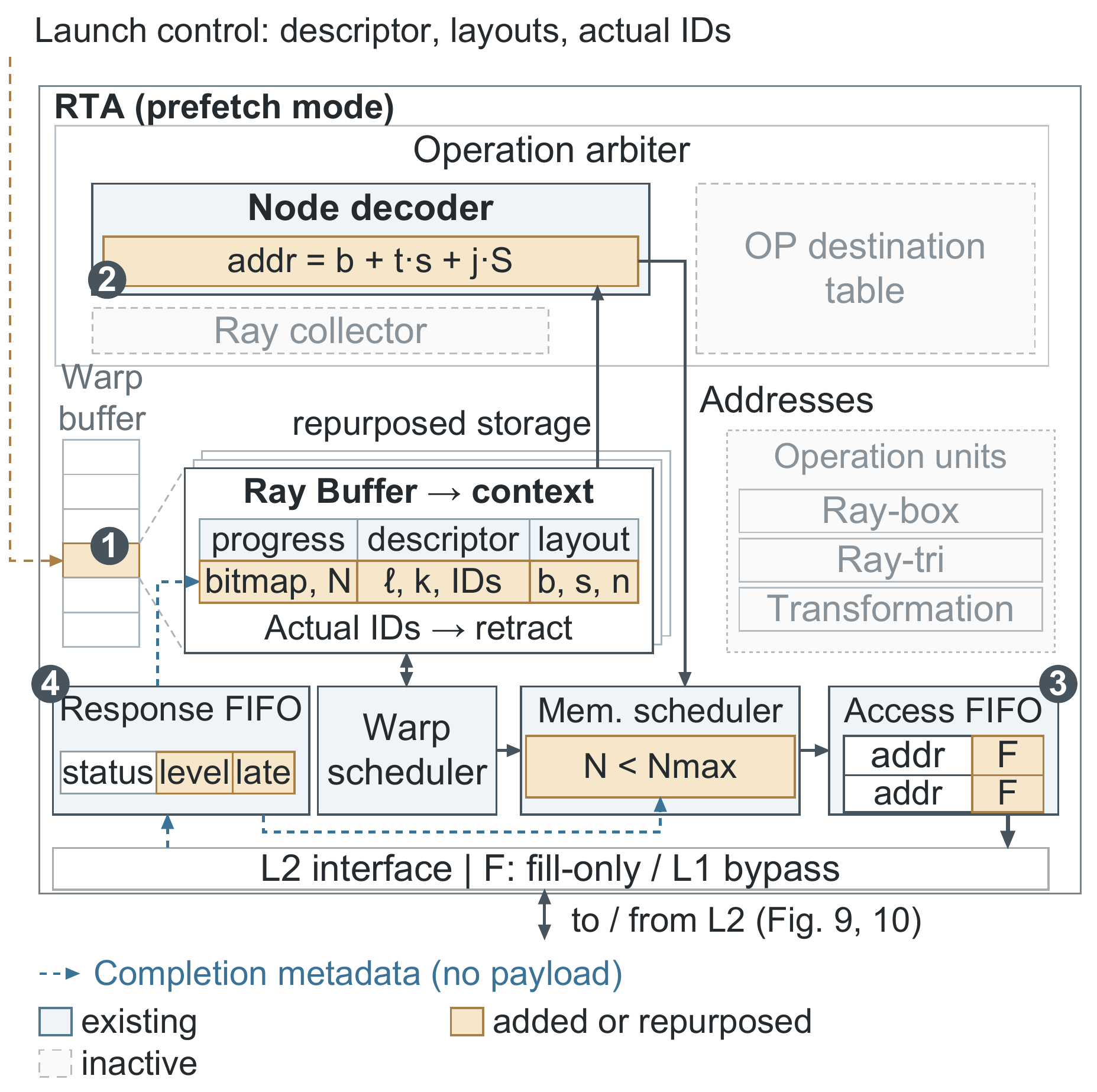}
  \vspace{-1em}
  \caption{RTA prefetch mode.}
  \label{fig:rta_prefetch_mode}
\end{figure}

\sys{} adapts the RTA's local state, memory scheduling, and request
tracking to prefetch expert weights without issuing an SM instruction
for each request. The underlying organisation follows Vulkan-Sim
and TTA~\cite{vulkansim,tta}. Figure~\ref{fig:rta_prefetch_mode} traces
address generation, request issue, and completion in prefetch mode.
Table~\ref{tab:reuse} summarises the hardware support.

\begin{table}[t]
  \centering
  \caption{Hardware reuse and extensions in \sys.}
    \vspace{-1em}
  \label{tab:reuse}
  \small
  \setlength{\tabcolsep}{3pt}
  \begin{tabularx}{\columnwidth}{@{}
    >{\raggedright\arraybackslash}p{0.30\columnwidth}
    >{\raggedright\arraybackslash}X@{}}
    \toprule
    Component & Reuse and modification \\
    \midrule
    RTA local SRAM &
      Reused for layouts, candidate IDs, tile progress,
      and issue bitmap. \\

    Node decoder &
      Repurposed for address generation, ownership checks,
      and bounds checks. \\

    RTA request path &
      Reused scheduling and tracking; fill-only tags
      and metadata completions added. \\

    RTA issue control &
      Occupancy-based issue limits and
      resynchronisation frontier added. \\
    \midrule
    Launch control &
      Extended for layouts, descriptors, router feedback,
      and context events. \\

    L2 line/miss state &
      Protection and demand-seen bits added,
      shared across sectors. \\

    Protection accounting &
      New GPU-wide tile budget, per-set reservations,
      and release tracking. \\

    Memory arbitration &
      Demand priority at SM port and L2 ingress;
      periodic SM prefetch grants. \\
    \bottomrule
  \end{tabularx}
\end{table}

Each RTA stores the current layer's layouts, candidate IDs, and tile
progress in its local SRAM~\stepnum{1}. A tile is a contiguous slice
of a stored expert matrix, with cache-line-aligned boundaries so that
distinct tiles do not share an L2 line. A static ownership function
assigns each candidate tile to one RTA. Each RTA enumerates only its
assigned tiles and uses an issue bitmap to distinguish unstarted
tiles from those whose issue has begun.
Figure~\ref{fig:tile_ownership}(a) illustrates cyclic ownership, which
distributes prefetch work without constraining FFN CTA placement.

The node-decoder datapath generates sector addresses from these
layouts~\stepnum{2}. For expert~$e$, matrix~$m\in\{13,2\}$, and
tile~$t$, the layout provides base address $b_{e,m}$, tile stride
$s_{e,m}$, and valid length $n_{e,m,t}$. Sector~$j$ has address
\begin{equation}
  \begin{aligned}
    a(e,m,t,j) &= b_{e,m}+t\,s_{e,m}+jS,\\
    &\qquad 0\le jS<n_{e,m,t},
  \end{aligned}
  \label{eq:design:address}
\end{equation}
where $S$ is the sector size. The evaluated hierarchy uses 32-byte
sectors and 128-byte lines. The datapath forms the tile base, advances
the sector offset, and checks the supplied bounds; address generation
does not depend on returned weight data.

Each generated request carries a \fillonly{} tag, bypasses L1 lookup
and allocation, and accesses shared L2~\stepnum{3}. The evaluated
FFN kernels use \texttt{cp.async.cg}, which also bypasses L1 for
weight accesses~\cite{ptxisa}; prefetch and demand requests therefore
meet in L2. A valid-sector hit completes without accessing DRAM.
A miss allocates an MSHR, fetches the sector, and installs it in L2;
requests to an outstanding sector merge. If demand joins a speculative
transaction, the merged transaction receives demand priority at the
supported arbitration points and delivers data to the demand requester.

The RTA receives completion metadata containing request status,
partition occupancy, and late-request information~\stepnum{4}.
Weight payloads remain in the memory hierarchy, with a DRAM-to-L2
transfer on a miss. Each RTA issues a line's four sectors consecutively
and retains their shared progress state until issue and completion
finish. Thus, the RTA can track transfer progress without receiving
or processing the weights themselves.

Requests use the application's address-translation and access-check
path. A speculative access that cannot be translated or serviced
under the current mapping is abandoned; normal demand handles any
required fault. The runtime keeps allocations and layouts valid
while requests remain outstanding and updates the layout table before
prefetching relocated weights. Prefetching reads immutable weights
and changes cache residency; actual routing remains authoritative
for inference computation. Section~\ref{sec:design:order} describes
protection and context retirement.

\subsection{Bounded L2 Protection and Tile Lifecycle}
\label{sec:design:order}
\label{sec:design:gating}

\begin{figure}[t]
  \centering
  \includegraphics[width=0.9\columnwidth]{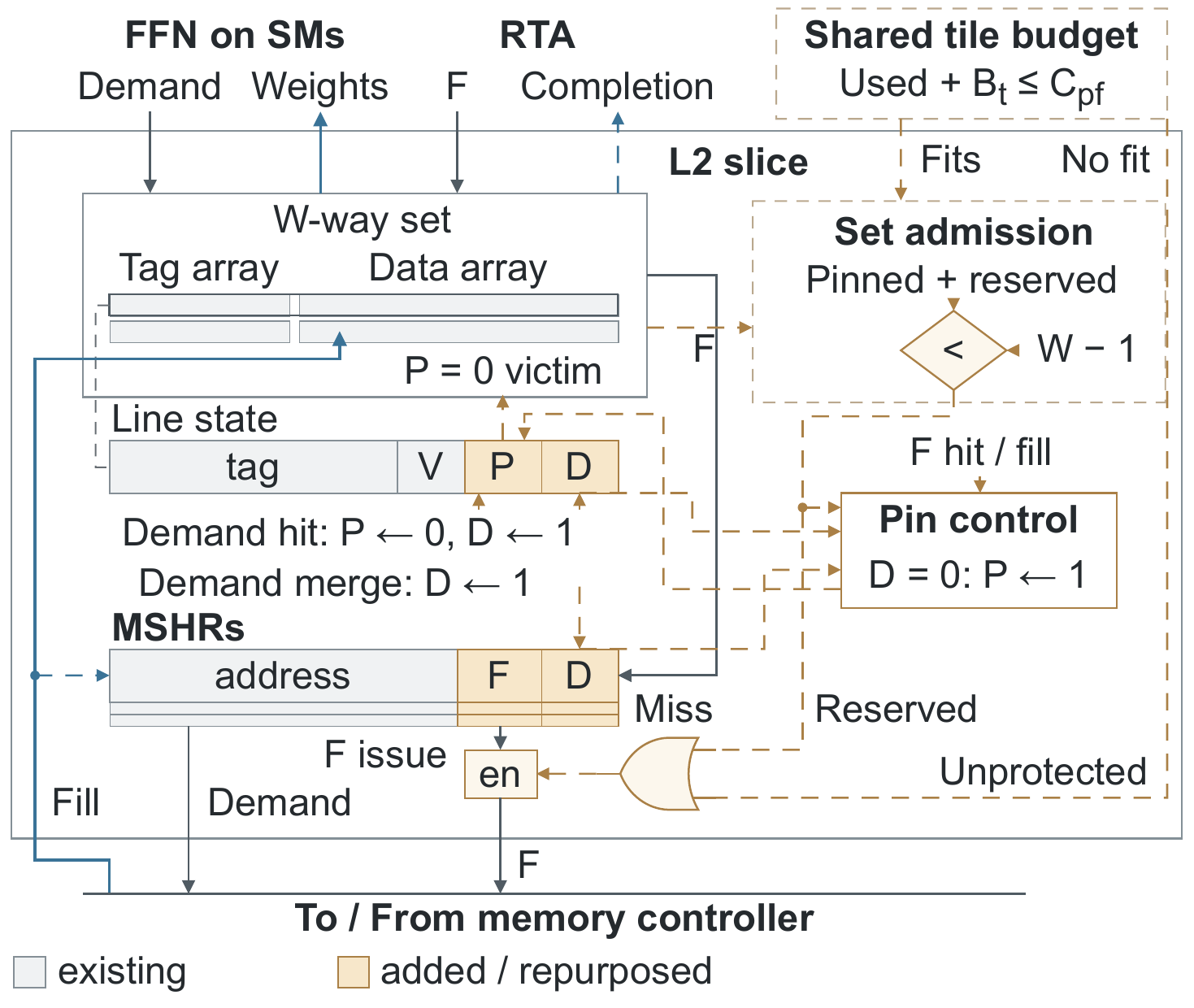}
  \vspace{-1em}
  \caption{L2 protection and admission.}
  \label{fig:l2_slice}
\end{figure}

\sys{} controls which weight tiles receive protection, when their
lines become replaceable, and when pending work is discarded.
Prefetch issue prioritises shared-expert tiles because their use is
known before routing, followed by routed-expert tiles. Within each
group, $W_{13}$ precedes $W_2$; within each matrix, tiles follow the
kernel's logical CTA dispatch order. Each RTA preserves this order
among its assigned tiles, giving early consumers more lead time
without changing CTA scheduling or imposing a global completion
order. Figure~\ref{fig:l2_slice} shows the cache support for
protecting the resulting fills.

All RTAs draw from one per-layer protection budget,
$C_{\mathrm{pf}}$. Let $\mathcal A_{\ell}$ contain tiles with an
unreleased protection allocation, including tiles with pending fills.
The charged footprint is
\begin{equation}
  U_{\ell}=\sum_{t\in\mathcal A_{\ell}}B_t\le C_{\mathrm{pf}},
  \qquad
  B_t=L\left\lceil\frac{n_t}{L}\right\rceil,
  \label{eq:design:capacity}
\end{equation}
where $L$ is the L2 line size and $n_t$ is the tile's valid length.
Charging the full tile footprint at admission accounts for both
resident and pending protected data. A tile that fits the budget
can obtain protection subject to set admission. Otherwise, its
requests may still issue and fill L2 without protection. Thus,
$C_{\mathrm{pf}}$ bounds protected occupancy; it does not require
the complete active-expert footprint to fit in L2.

Within each set, protected admission reserves a way before allowing
a fill to install a pin. In a $W$-way set, pinned ways and pending
reservations together occupy at most $W-1$ ways, leaving an unpinned
replacement candidate for demand. A protected request that cannot
obtain a reservation is deferred. Requests admitted without protection
when the global budget is full do not acquire pins. A valid-sector
hit can protect its resident line under the same admission rules;
a miss installs protection when data arrives. A line's four sectors
share one protection record, and replacement selects unpinned
victims. Demand therefore retains a replacement candidate, although
it may still wait for MSHRs or memory service.

The first consuming FFN access clears the line's pin without
invalidating its data and records demand-seen state in the line
and any pending miss record. Later sector responses check this state
before installing protection, preventing a late prefetch from
repinning a line whose demand has already arrived. Subsequent
accesses by other sectors or tokens follow ordinary cache replacement.
Protection is released per line, whereas budget allocations are
returned per tile. A tile remains charged while any line is pinned
or reserved, or while further lines can acquire protection under
its allocation. Once no further line can acquire protection, the
allocation returns when its last pin or reservation is released.
The resident pin count can therefore fall before the charged tile
footprint decreases.

When routing completes, the RTA retracts unstarted tiles for experts
in $\widehat{\mathcal E}_{\ell}\setminus\mathcal E_{\ell}$,
using the issue bitmap to identify work already started. Started
tiles finish under the existing traffic controls. Resident lines
for retracted experts lose protection, and pending fills for these
experts must complete without acquiring new protection. Their
allocations retire under the same lifecycle rules. Shared experts
are never retracted; actual experts absent from the prediction are
fetched on demand.

The RTA context persists across attention, routing, and FFN launches,
allowing pending tiles to continue issuing during the FFN under
demand priority, throttling, and resynchronisation. As L2 hits reduce
FFN demand traffic to DRAM, available bandwidth can serve prefetches
still ahead of consumption. On context retirement, issue stops,
outstanding requests drain, and remaining protection is cleared
without invalidating data. The RTA accepts another context or
ray-tracing work only after this state retires. Requests,
reservations, and release events remain associated with their
issuing context so that late responses cannot modify a later
layer's protection state.

\subsection{Demand Priority and Prefetch Issue Control}
\label{sec:design:demand}

\begin{figure}[t]
  \centering
  \includegraphics[width=0.9\columnwidth]{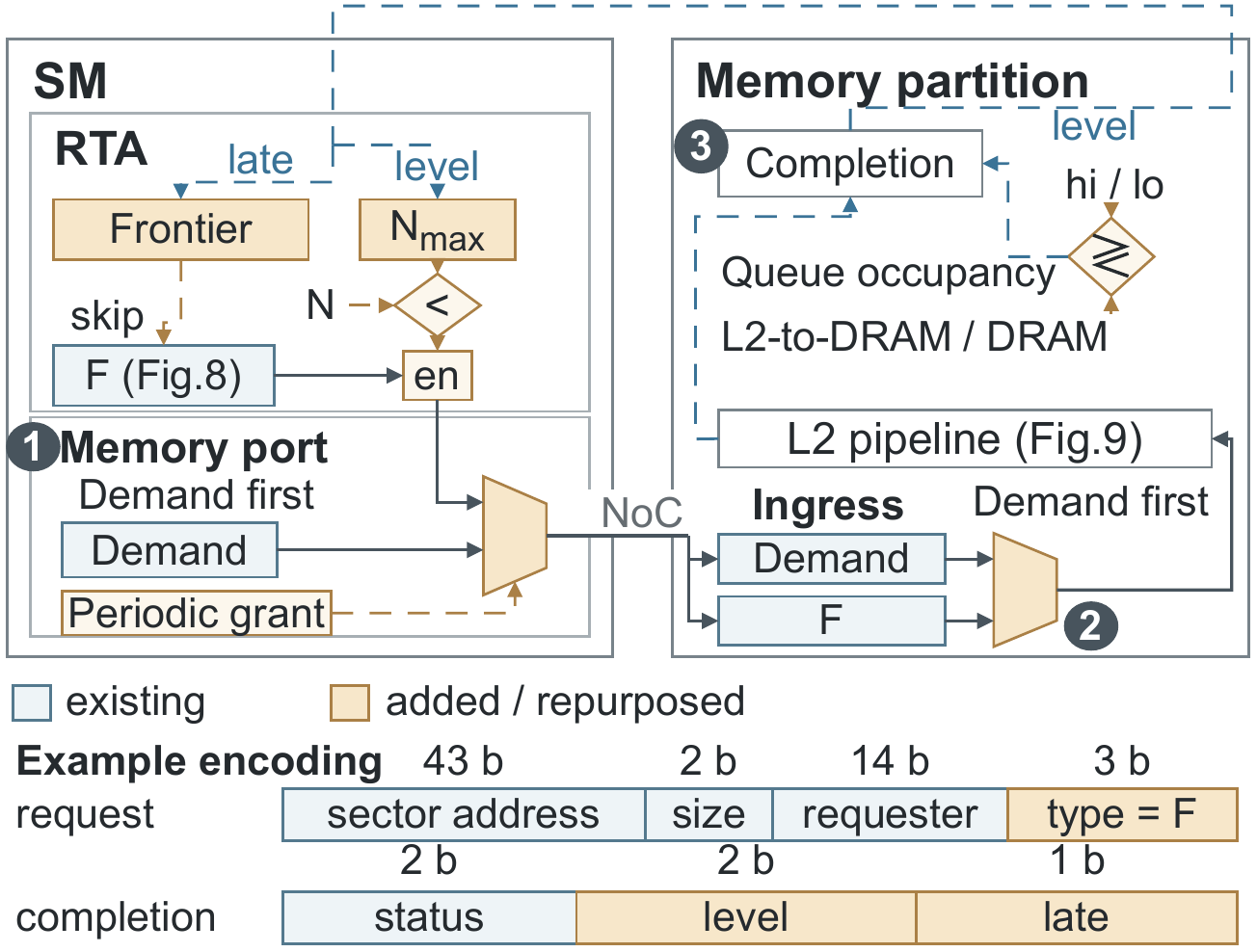}
  \vspace{-1em}
  \caption{\sys{} flow control.}
  \label{fig:flow_control}
\end{figure}

While the protection budget bounds protected L2 occupancy,
\sys{} regulates prefetch traffic through the controls in
Figure~\ref{fig:flow_control}. These controls apply during attention
and when prefetching continues into the FFN. The \fillonly{} tag
distinguishes prefetches at the SM memory port~\stepnum{1} and
L2 ingress~\stepnum{2}. At the SM port, prefetches preferentially
use cycles left idle by demand; periodic grants prevent starvation
at that port. At L2 ingress, eligible demand requests are selected
first. Outstanding transactions retain their MSHR entries until
completion, and the DRAM controller preserves baseline FR-FCFS
scheduling. These policies limit contention without preempting
earlier DRAM commands or eliminating their queue and bank-timing
effects.

To regulate outstanding traffic, each completion reports a quantised
occupancy level from the serving partition's L2-to-DRAM and DRAM
queues~\stepnum{3}. Each RTA tracks its outstanding-request count,
$N$, and adjusts its issue limit, $N_{\max}$, using this feedback.
High occupancy reduces the limit; low occupancy restores its nominal
value. Separate high and low thresholds provide hysteresis.
New issue pauses whenever $N\ge N_{\max}$, while outstanding
requests drain and completions return traffic credits. Because
feedback arrives on completions, the reduced limit retains a
nonzero probing allowance, permitting continued sampling when work
and admission capacity are available. A request can issue only
when its tile is eligible, $N<N_{\max}$, and the memory path accepts
the request.

During FFN execution, late-request feedback guides resynchronisation
with demand. At L2, demand-seen state or a merge with an outstanding
demand miss marks a prefetch as late, and the completion returns
this mark to the RTA. Each RTA maintains a frontier in its tile
order. A late completion for tile~$t$ advances the frontier
monotonically to $t$; unissued tiles behind the frontier are skipped,
while issued requests complete normally. Dispatch order approximates
consumption progress, so a late access to $t$ does not establish
that every earlier tile has been consumed. Skipping such work may
reduce prefetch coverage, but the FFN still fetches all required
weights through its normal demand path. Resynchronisation therefore
affects prefetch benefit while preserving inference correctness.

\section{Experimental Methodology}
\label{sec:method}

\subsection{Simulated System and Calibration}
\label{sec:method:sim}

We evaluate \sys{} using an extended version of
Accel-Sim~\cite{accelsim,t3,moehub,dysharp}, configured with the RTX~4090
parameters~\cite{adawp} in Table~\ref{tab:config} and one RTA per SM modeled
after Vulkan-Sim~\cite{vulkansim}. Kernel traces are captured on an
RTX~4090 using NVBit~\cite{nvbit}. Most experiments evaluate a single MoE decode
layer comprising attention and the expert FFN; a separate experiment
evaluates two consecutive layers. Within each workload, all
configurations execute identical attention and FFN kernels to compare
the effects of prefetching on layer time. Expert FFNs use INT4 or
INT8 GEMV kernels. DeepSeek-V2-Lite uses a GQA attention proxy with
the same KV byte count as its MLA attention, while the Mixtral
capacity-boundary experiment uses the Qwen3 attention trace at 2k.

We calibrate the baseline simulator against execution times measured
on the RTX~4090 at nine points covering INT8 expert FFNs with cold
and warm L2 and attention at 2k--32k context. Absolute relative error
is within 10\% at every calibration point, with a mean absolute
percentage error of 4.8\%. These calibration points cover baseline
kernel execution; the proposed RTA extensions are evaluated in
simulation.

\begin{table}[t]
  \centering
  \caption{Simulated GPU and \sys{} configuration.}
    \vspace{-1em}
  \label{tab:config}
  \footnotesize
  \setlength{\tabcolsep}{3pt}
  \begin{tabularx}{\columnwidth}{@{}
    >{\raggedright\arraybackslash}p{0.30\columnwidth}
    >{\raggedright\arraybackslash}X@{}}
    \toprule
    Parameter & Value \\
    \midrule
    \multicolumn{2}{@{}l}{\textit{GPU configuration}} \\
    SMs & 128 at 2.7\,GHz \\
    L1/shared memory & 128\,KiB per SM; adaptive partitioning \\
    L2 & 72\,MiB; 24 channels $\times$ 4 sub-partitions;
      32\,B sectors, 128\,B lines; LRU \\
    DRAM & GDDR6X, 21\,Gbps; 1008\,GB/s;
      FR-FCFS; 256-entry queue \\
    Fixed delays & L1: 34; L2 ROP: 255; DRAM: 391 \\
    \midrule
    \multicolumn{2}{@{}l}{\textit{\sys{} configuration}} \\
    RTAs & One per SM (Vulkan-Sim model) \\
    Nominal issue limit & 64 outstanding requests per RTA \\
    Protection budget & $C_{\mathrm{pf}}=35\times10^6$\,B, GPU-wide \\
    Queue thresholds & High/low: 90\%/70\% \\
    Demand priority & SM port and L2 ingress \\
    Prefetch grant & Every 16 cycles when throttled \\
    \bottomrule
  \end{tabularx}
\end{table}

\begin{table}[t]
  \centering
  \caption{Workloads and active-expert weight footprints.
    $E$: routed experts; $k$: routed experts selected per token;
    $s$: total shared-expert width in routed-expert units.
    Wt is the per-layer footprint at batch size~1 unless noted;
    MB denotes $10^6$ bytes. Wt/L2 uses the 72\,MiB capacity.}
  \label{tab:workloads}
  \footnotesize
  \setlength{\tabcolsep}{3pt}
  \begin{tabularx}{\columnwidth}{@{}
    >{\raggedright\arraybackslash}Xccrr@{}}
    \toprule
    Model & Quant & $E/k/s$ & Wt (MB) & Wt/L2 (\%) \\
    \midrule
    Qwen3-30B-A3B & INT4 & 128/8/0 & 18.9 & 25 \\
    DeepSeek-V2-Lite & INT4 & 64/6/2 & 34.6 & 46 \\
    Qwen1.5-MoE & INT4 & 60/4/4 & 34.6 & 46 \\
    Phi-3.5-MoE & INT4 & 16/2/0 & 78.6 & 104 \\
    Qwen1.5-MoE & INT8 & 60/4/4 & 69.2 & 92 \\
    Mixtral-8$\times$7B & INT4 & 8/2/0 & 176 & 233 \\
    \midrule
    Qwen3, $B{=}2/4$ & INT4 & 128/8/0 & 37.7 / 68.4 & 50 / 91 \\
    \bottomrule
  \end{tabularx}
\end{table}

\subsection{Workloads}
\label{sec:method:workloads}

Table~\ref{tab:workloads} lists six model--precision configurations
from five MoE models~\cite{qwen3,deepseekv2,phi35moe,mixtral}, spanning active-expert weight footprints below,
near, and above L2 capacity and including models with and without
shared experts. Qwen1.5-MoE is evaluated in both INT4 and INT8 to
examine the effect of weight precision. Unless stated otherwise,
experiments use a 2k context and batch size~1. For Qwen3-30B-A3B
INT4, we evaluate contexts of 512, 1k, 2k, 4k, 8k, 16k, and 32k
at batch size~1, and batch sizes 1, 2, and 4 at 2k. Bandwidth
profiling additionally includes batch size~8. For larger batches,
the active weight footprint reflects the union of selected experts,
as reported in the final table row.
Sensitivity experiments vary prediction quality, expert-ID lead time,
the nominal per-RTA in-flight limit (32, 64, and 128), and L2 capacity
(18, 36, and 72\,MiB) on selected workloads. L2-capacity comparisons
use a no-prefetch baseline with the same capacity. A two-layer
Qwen3-30B-A3B INT4 experiment at 2k examines prefetching across
successive layers, with each layer using its own attention window.

\subsection{Baselines and Metrics}
\label{sec:method:baselines}

\sys{} and SW-Hint receive the same candidate lists at the same time.
For \emph{predictor-weighted} results, we average simulated layer
times over the predictor's measured per-token error distribution
(RTX~4090, approximately 79--85\% Top-$k$ recall)~\cite{fate}
before computing speedup. \emph{Oracle} lists expose actual experts
early and are used for mechanism and sensitivity studies unless
prediction error is varied. Memory limits restrict Mixtral to
oracle evaluation; it is excluded from the five-configuration
geometric mean.

We compare four configurations:
\begin{itemize}[nosep]
  \item \emph{No-prefetch}: identical attention and FFN kernels
    without prefetching.

  \item \emph{SW-Hint}: idealised
    \texttt{prefetch.global.L2} prefetching~\cite{kvl2} with a
    6.7\,$\mu$s CUDA-graph issue gap, no dropped hints, and omitted
    SM issue overhead. It provides no demand priority,
    memory-state-based throttling, or router-feedback retraction.

  \item \emph{Static Prefetch}: graph-inserted
    prefetching~\cite{preserve} of an oracle-ordered weight prefix,
    with a fixed 6.3\,MiB budget selected for the 2k window.

  \item \emph{\sys}: the full design in Section~\ref{sec:design},
    using Table~\ref{tab:config}'s defaults across models and
    contexts except in ablations and sensitivity sweeps.
\end{itemize}

We also include the \emph{DRAM roofline} which bounds layer time by the transfer time of
required expert-weight and KV bytes at peak DRAM bandwidth,
assuming these bytes must be read from DRAM. Where available,
we tighten this bound by taking its maximum with the L2-resident
layer time. Roofline speedup is baseline time divided by this bound.
We report layer speedup and percentage attention-time change
relative to no-prefetch~\cite{t3}. FFN-phase DRAM reads include concurrent
prefetch traffic. Per-token decode-time estimates combine simulated
layer times with real-GPU overhead measurements~\cite{moehub}.

\section{Evaluation}
\label{sec:eval}

\subsection{Overall Performance}
\label{sec:eval:overall}

\begin{figure}[t]
  \centering
  \includegraphics[width=0.9\columnwidth]{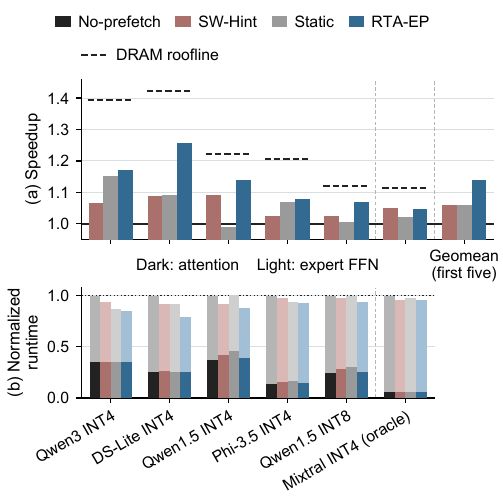}
      \vspace{-1em}
\caption{Layer performance at 2k context and batch size~1.}
  \label{fig:main}
\end{figure}

\sys{} achieves $1.07$--$1.26\times$ per-layer speedup over
no-prefetch across the five predictor-weighted configurations
(geometric mean $1.14\times$), reaching 84--96\% of the DRAM
roofline (Figure~\ref{fig:main}(a)). It outperforms both software
prefetching schemes on all five configurations, with a geometric-mean
improvement of 7.7\% over SW-Hint. Combining simulated layer times
with real-GPU overhead measurements~\cite{moehub} yields estimated
per-token decode-time reductions of 9.8\% for Qwen3-30B-A3B and
9.9\% for Qwen1.5-MoE INT4. On oracle-only Mixtral, \sys{} and
SW-Hint achieve similar speedups of $1.046\times$ and
$1.049\times$, respectively.

The phase breakdown in Figure~\ref{fig:main}(b) shows that \sys{}
preserves more of the FFN time savings by limiting interference
with attention. On the three configurations with DRAM-bandwidth-bound
attention (Qwen1.5-MoE INT4/INT8 and Phi-3.5-MoE), SW-Hint and
static prefetching increase attention time by 10--16\% and
20--24\%, respectively, offsetting part of their FFN gains.
\sys{} limits this increase to 3--6\%, retaining a larger layer-level
benefit. Section~\ref{sec:eval:attribution} examines the contributing
execution and traffic controls and their effectiveness under
prediction error.

\subsection{Where the Gains Come From}
\label{sec:eval:attribution}

\begin{figure}[t]
  \centering
  \includegraphics[width=0.9\columnwidth]{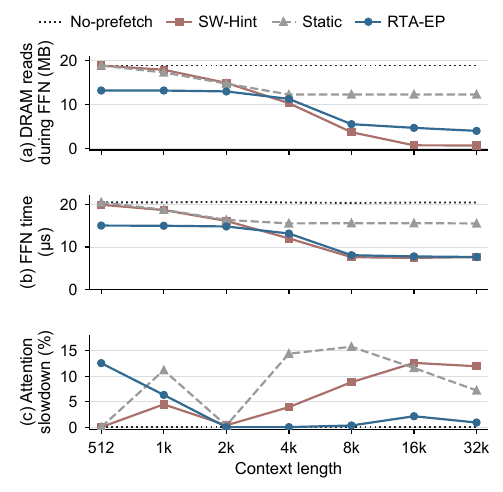}
      \vspace{-1em}
  \caption{Prefetch traffic and phase time.}
  \label{fig:bytes_tax}
  \Description{Three panels compare no-prefetch, SW-Hint, static
    prefetching, and \sys{} across contexts from 512 to 32k, showing
    FFN-phase DRAM reads, FFN time, and attention slowdown.}
\end{figure}

Figure~\ref{fig:bytes_tax} and Table~\ref{tab:ladder} use
Qwen3-30B-A3B INT4 at batch size~1, with oracle lists unless errors
are injected and a nominal limit of 64 outstanding requests per RTA.
FFN-phase DRAM reads include concurrent prefetch traffic.
Early issue expands the usable attention window. At 2k, \sys{}
reduces FFN-phase DRAM reads from 18.9 to 13.0\,MB, versus
14.9\,MB for SW-Hint; FFN times are 14.81 and 16.12\,$\mu$s,
respectively. SW-Hint's 6.7\,$\mu$s issue gap consumes 59\% of the
11.3\,$\mu$s baseline attention window, whereas \sys{} starts with
attention. Early RTA also differs from SW-Hint in staging support,
so their comparison does not isolate issue timing.

Timely arrival matters more than FFN-phase traffic volume alone.
At 32k, SW-Hint and \sys{} read 0.63 and 3.97\,MB during the FFN,
yet take nearly identical times of 7.63 and 7.64\,$\mu$s.
Request traces show that \sys{} completes all $W_{13}$ prefetches
before attention ends; later completions serve $W_2$, and 99.3\%
arrive by their first demand access. Consumption-order issue lets
$W_2$ transfers overlap $W_{13}$ execution, so the full weight set
need not arrive before the FFN starts.
Demand priority preserves FFN gains by limiting attention
interference. At 32k, enabling priority while holding feedback
and post-routing throttling fixed reduces attention slowdown from
6.3\% to 0.9\% and raises layer speedup from $1.08\times$ to
$1.13\times$ (Table~\ref{tab:ladder}). Individual controls do not
improve every operating point: priority alone reaches
$1.14\times$, and disabling L2 protection leaves rounded speedup
unchanged at $1.13\times$. At 512 tokens, \sys{} adds
0.8\,$\mu$s to attention but saves 5.4\,$\mu$s in the FFN,
illustrating the balance between overlap and interference.

Router feedback preserves more benefit under prediction error.
With two wrong experts at 2k, retraction raises speedup from
$1.09\times$ to $1.13\times$, versus $1.01\times$ for SW-Hint,
and reduces FFN-phase DRAM reads from 17.54 to 16.12\,MB.
Feedback cancels unstarted tiles and releases protection for
incorrectly predicted experts; issued requests complete normally.
This comparison measures the combined effect of cancellation
and protection release.

\begin{table}[t]
  \centering
  \caption{Executor and retraction ablations.}
        \vspace{-1em}
  \label{tab:ladder}
  \footnotesize
  \setlength{\tabcolsep}{3pt}
  \begin{tabularx}{\columnwidth}{@{}>{\raggedright\arraybackslash}Xcccc@{}}
    \toprule
    & \multicolumn{2}{c}{2k context}
    & \multicolumn{2}{c}{32k context} \\
    Configuration & Speedup & Slowdown & Speedup & Slowdown \\
    \midrule
    SW-Hint
      & 1.16$\times$ & $+0.4\%$
      & 1.03$\times$ & $+11.9\%$ \\
    Early RTA
      & 1.24$\times$ & $+7.9\%$
      & 1.02$\times$ & $+13.4\%$ \\
    RTA (feedback)
      & 1.25$\times$ & $+2.0\%$
      & 1.08$\times$ & $+6.3\%$ \\
    RTA (priority)
      & 1.24$\times$ & 0
      & 1.14$\times$ & $+0.2\%$ \\
    \sys{} (both)
      & 1.22$\times$ & 0
      & 1.13$\times$ & $+0.9\%$ \\
    \midrule
    \multicolumn{5}{@{}l}{
      \emph{2k, wrong experts: retraction off / on}} \\
    1 wrong expert
      & \multicolumn{2}{c}{1.15$\times$ / 1.17$\times$}
      & & \\
    2 wrong experts
      & \multicolumn{2}{c}{1.09$\times$ / 1.13$\times$}
      & & \\
    SW-Hint, 1 / 2 wrong
      & \multicolumn{2}{c}{1.07$\times$ / 1.01$\times$}
      & & \\
    \bottomrule
  \end{tabularx}

\smallskip
\parbox{\columnwidth}{\raggedright
 All RTA variants retain L2 staging and resynchronisation.
Early RTA disables demand priority, occupancy feedback,
and post-routing throttling; the others enable
post-routing throttling and their named controls.}
\end{table}

\subsection{Context Length, Batch Size, and Model Shape}
\label{sec:eval:regimes}

\begin{figure}[t]
  \centering
  \includegraphics[width=0.9\columnwidth]{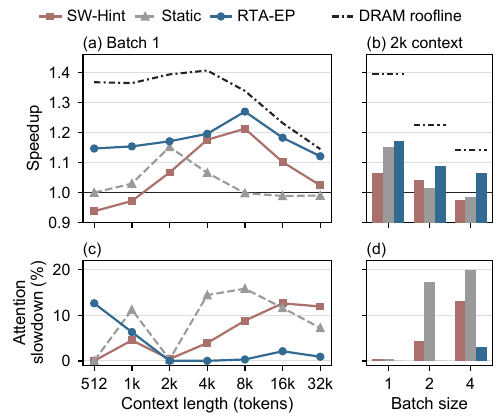}
    \vspace{-1em}
  \caption{Context and batch sensitivity.
    (a)(c) Context length at batch size~1;
    (b)(d) batch size at 2k context.}
  \label{fig:regime}
\end{figure}

Figure~\ref{fig:regime} evaluates Qwen3-30B-A3B INT4 across context
lengths and batch sizes. \sys{} and SW-Hint use predictor-weighted
times; static prefetching uses oracle lists.

Longer contexts provide more transfer time but increase attention's
share of layer execution. \sys{} outperforms SW-Hint at every
evaluated context, reaching $1.27\times$ speedup at 8k and
$1.12\times$ at 32k. As attention's baseline time share rises from
60\% to 80\%, FFN savings have less influence on layer latency.
At 16k--32k, \sys{} limits attention slowdown to 1--2\%, compared
with 12--13\% for SW-Hint.
Larger batches increase weight demand faster than the available
transfer opportunity. At 2k, increasing batch size from 1 to 4
expands the active-expert union from 8 to 29 and its weights from
18.9 to 68.4\,MB. Attention time grows from 11.3 to
24.7\,$\mu$s, but DRAM utilisation also rises from 37\% to 68\%.
\sys{} speedup consequently decreases from $1.17\times$ to
$1.06\times$, with 0--3\% attention slowdown. SW-Hint slows
attention by 13\% at batch~4, reducing layer speedup to $0.97\times$.

Shared experts provide useful prefetch work without prediction
error. Shared-only prefetching achieves $1.12\times$ on
DeepSeek-V2-Lite and $1.11\times$ on Qwen1.5-MoE INT4; adding oracle
routed experts raises these to $1.25\times$ and $1.14\times$.
Known use does not ensure completion before attention ends:
shared-only transfers are 99.6\% and 40.6\% complete, respectively,
showing that coverage also depends on the transfer window.
A large weight footprint reduces the fraction that can be staged.
Mixtral activates 176\,MB of weights, $2.3\times$ the L2 capacity.
\sys{} transfers 5.4\,MB during its 11.3\,$\mu$s attention window,
covering only 3\% of the footprint. This limited coverage yields
similar oracle speedups of $1.046\times$ for \sys{} and
$1.049\times$ for SW-Hint.

\subsection{Design Sensitivity}
\label{sec:eval:sensitivity}

\begin{figure}[t]
  \centering
  \includegraphics[width=0.85\columnwidth]{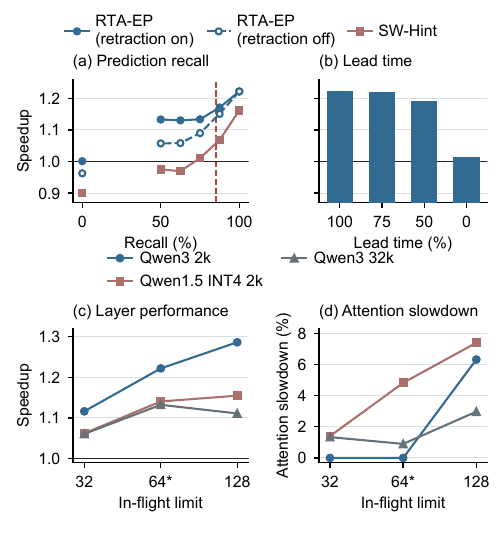}
  \vspace{-2em}
  \caption{Design sensitivity.
    (a) Expert recall, (b) prefetch lead time, and
    (c)(d) per-RTA in-flight limit.
    }
  \label{fig:accuracy}
\end{figure}

\textbf{Prediction accuracy.}
As shown in Figure~\ref{fig:accuracy}(a), at 50\% recall, \sys{} achieves $1.13\times$ with retraction,
versus $1.06\times$ without it and $0.98\times$ for SW-Hint.
With all eight experts mispredicted, speedups are $1.001\times$,
$0.963\times$, and $0.899\times$, respectively. Retraction thus
limits losses from incorrect predictions. %

\textbf{Lead time.}
Halving lead time relative to baseline attention duration reduces
speedup from $1.22\times$ to $1.19\times$; eliminating it leaves
$1.02\times$, showing the importance of overlap. Two consecutive
Qwen3 layers at 2k achieve $1.20\times$ combined speedup, with
each layer's prefetching starting with its own attention.

\textbf{In-flight depth.}
For Qwen3 at 2k, increasing the limit from 32 to 64 raises speedup
from $1.12\times$ to $1.22\times$. At 128, Qwen3 and Qwen1.5-MoE
INT4 reach $1.29\times$ and $1.15\times$, but slow attention by
6.3\% and 7.4\%. At 32k, increasing Qwen3's limit from 64 to 128
adds interference with little FFN benefit, reducing speedup from
$1.13\times$ to $1.11\times$.

\textbf{L2 capacity.}
At 2k, halving L2 to 36\,MiB preserves rounded speedups of
$1.22\times$, $1.14\times$, and $1.12\times$ for Qwen3,
Qwen1.5-MoE INT4, and Phi-3.5-MoE, respectively, relative to
capacity-matched baselines. Qwen3 retains $1.22\times$ at
18\,MiB. Peak protected footprints are 6.0--7.4\,MB; these results
therefore cover capacities that accommodate the staged subset.

\subsection{Hardware Overhead}
\label{sec:eval:cost}

We estimate the added hardware cost under \sys{}'s RTA-reuse
organization. We synthesize reference RTL for address generation,
issue control, L2 protection and allocation tracking, and request
arbitration using Yosys~0.33 and the ASAP7 predictive 7-nm FinFET
standard-cell library~\cite{yosys,asap7}. Aggregating the independently
synthesized blocks across 128 RTAs, 96 L2 subpartitions, and shared
control, and charging their full standard-cell area, gives
0.185\,mm$^2$.
The added L2 protection and demand-seen bits require 144\,KiB
across the 72\,MiB cache. The reference implementation additionally
stores an 8-bit expert identifier and a 14-bit allocation handle
per line to support retraction and budget release.
Mapping the added line metadata, pending-request state, and per-set
reservations to 256$\times$32-bit ASAP7 SRAM
macros~\cite{asap7sram} allocates 2{,}592\,KiB, including capacity
rounding, and occupies 1.076\,mm$^2$ from macro LEF geometry.
The additions therefore total 1.261\,mm$^2$, about 0.2\% of
the 608.5\,mm$^2$ AD102 die of the RTX~4090~\cite{adawp}.

\vspace{-1em}
\section{Related Work}
\label{sec:related}

\textbf{Expert prediction and offloading.}
Prior systems use early expert information to overlap weight
transfers with computation~\cite{pregated,promoe,hobbit,fate,specprefetch,preattention,specmd,step,prescope}.
Offloading systems such as ProMoE and HOBBIT reduce the cost of
bringing experts from host memory into GPU memory~\cite{promoe,hobbit,moeinfinity,fiddler,hybrimoe,moelightning,klotski,adapmoe,daop,sidamoe}.
\sys adopts Fate's cross-layer router-reuse predictor~\cite{fate}
and targets a different transfer: moving device-resident expert
weights from DRAM into shared L2 before their FFN demand accesses.

\textbf{Software L2 prefetch.}
PRESERVE~\cite{preserve} inserts graph-level prefetch
operators to move weights and KV data from device memory
into L2 during collective communication. It uses compile-time
footprint estimates to limit prefetch volume and reduce cache
pollution. Intra-kernel KV prefetching overlaps transfers
of upcoming KV blocks with the current attention
computation~\cite{kvl2}.
\sys{} predicts experts before routing and uses RTAs to
prefetch their weights during attention, independently of
SM instruction issue. Runtime controls bound protected L2
capacity and regulate speculative traffic, while routing
feedback and FFN progress guide cancellation and release
of cache protection.

\textbf{RTA repurposing.}
Prior work repurposes idle RTAs for nearest-neighbour
search~\cite{rtnn,rtknns,arkade,juno}, tree traversal~\cite{tta}, hierarchical
search~\cite{hsu}, and page-table walks~\cite{heliostat}.
\sys reuses RTA state and request-handling resources for expert-weight
prefetching. Software-supplied IDs and layouts determine the addresses;
fill-only requests place the weights in shared L2 and return completion
metadata to the RTA. This lets the RTA track transfers without receiving
the weight payload, while FFN consumes the data through shared L2.

\textbf{Hardware address prefetchers.}
Stride, delta, and correlation
prefetchers~\cite{mta,caps,snake,apogee,jog2013,spare,imp,fdp} derive candidate addresses from
regularities in the demand stream. PF-LLM~\cite{pfllm} uses an LLM
to analyse static program context offline and generate hints for a
CPU hardware prefetcher. \sys instead receives candidate expert IDs
from a runtime predictor. Although each expert's internal weight
layout is regular, the expert selection varies across tokens.
The early IDs identify candidate experts before routing completes;
the registered layouts then supply the address structure needed
for autonomous prefetching.

\vspace{-1em}
\section{Conclusion}
\label{sec:conclusion}

We presented \sys{}, a hardware--software co-design that
repurposes idle RTAs for expert-weight prefetching in
small-batch MoE decoding. Early software prediction identifies
candidate experts before attention, enabling RTAs to stage
their weight tiles in shared L2 while the SMs execute attention.
Fixed weight layouts allow \sys{} to reuse RTA state and
memory-request machinery for autonomous address generation
and request issue. Bounded L2 protection retains selected
tiles, while demand-priority arbitration and issue throttling
limit interference with executing kernels. Actual routing
determines expert execution, preserving the model's computation.
By moving weight transfers ahead of FFN demand, \sys{}
achieves $1.07$--$1.26\times$ per-layer speedup over no
prefetching across five MoE model configurations, with a
geometric mean of $1.14\times$.

\bibliographystyle{ACM-Reference-Format}
\bibliography{references}

\end{document}